\documentclass[12pt]{article}
\usepackage[utf8]{inputenc}
\usepackage{amsmath,amsfonts,amssymb,mathtools}
\usepackage{graphicx,psfrag,epsf}
\usepackage{enumerate}
\usepackage{natbib}
\usepackage{url}
\usepackage{booktabs}
\usepackage{float}
\usepackage[ruled,vlined]{algorithm2e}
\usepackage{amsthm}

\newcommand{\SuppRealDataUserWeight}{Supplementary Appendix~K}
\newcommand{\SuppBHDiagnostic}{Supplementary Appendix~E}

\newcommand{\SuppPreliminaries}{Supplementary Appendix~B}

\newcommand{\SuppEM}{Supplementary Appendix~B}
\newcommand{\SuppJeffreysPrior}{Supplementary Appendix~I}
\newcommand{\SuppBasuSimulation}{Supplementary Appendix~D}
\newcommand{\SuppMappingAnalysis}{Supplementary Appendix~G}
\newcommand{\SuppTransformationProof}{Supplementary Appendix~H}
\newcommand{\SuppTwoCovariateSimulation}{Supplementary Appendix~F}
\newcommand{\SuppLLMPrompts}{Supplementary Appendix~L}
\newcommand{\SuppLLMWeights}{Supplementary Appendix~L}
\newcommand{\SuppRealDataTree}{Supplementary Appendix~J}
\newcommand{\SuppFDRProof}{Supplementary Appendix~A}

\theoremstyle{plain}
\newtheorem{theorem}{Theorem}
\newtheorem{assumption}{Assumption}

\theoremstyle{definition}

\usepackage{xcolor}
\usepackage[normalem]{ulem}
\begin{document}

\def\spacingset#1{\renewcommand{\baselinestretch}{#1}\small\normalsize}
\spacingset{1.50}

\begingroup
\centering
\renewcommand{\thefootnote}{\fnsymbol{footnote}}
{\Large\bfseries A Utility-Based Framework for Multiple Testing:\\
Validity, Optimality and Interpretability\par}
\smallskip
Changlin He, Yuanhui Luo, and Xinzhou Guo\footnote{Corresponding author: Xinzhou Guo. Email: \texttt{xinzhoug@ust.hk}.}\par
The Hong Kong University of Science and Technology, Hong Kong, China\par
December 14, 2026\par
\endgroup
\setcounter{footnote}{0}
\renewenvironment{abstract}{\smallskip{\centering\bfseries Abstract\par}\noindent\ignorespaces}{\par}
\begin{abstract}
\normalsize

Multiple testing, the simultaneous evaluation of multiple hypotheses, is central to modern scientific research. Classical procedures, which rank hypotheses by p-values, have been extensively studied but may not fully align with modern scientific objectives and human decision-making procedures. This is because $p$-values primarily reflect signal strength and do not account for many real-world considerations, such as subgroup size, safety, and preferences elicited from domain experts. As a result, classical $p$-value-based procedures may fail to prioritize high-value hypotheses or maximize power weighted by practical importance. In this paper, we propose a utility-based framework that integrates p-values with practical and regulatory considerations through a utility function. By ranking hypotheses according to utility, our framework can naturally prioritize high-value discoveries and better align multiple testing with real-world scientific objectives and decision-making procedures. We establish three key properties for the proposed framework: (1) validity—false discovery rate control for any monotone utility function; (2) optimality—an optimal utility function for maximizing weighted power; and (3) interpretability—statistical interpretations of user-specified utility functions. Simulations and a reanalysis of panitumumab clinical trial data show that the proposed framework yields more interpretable and practically meaningful subgroup analysis results.

\end{abstract}

\noindent%

\vfill
\newpage
\spacingset{1.50} %

\section{Introduction}
Multiple testing refers to the statistical procedure of simultaneously evaluating multiple hypotheses. In modern scientific research, multiple testing plays an essential role and is widely used to facilitate scientific discoveries. For example, through multiple testing, researchers successfully identified that patients with advanced gastric cancer in the HER2-positive subgroup respond well to trastuzumab. This discovery ultimately led to regulatory approval of trastuzumab for treating advanced gastric cancer in the HER2-positive subgroup, despite its marginal efficacy in the overall population \citep{bang2010trastuzumab}. In addition to subgroup analysis, multiple testing has also been extensively applied in genomics to evaluate genetic variants associated with diseases, and in economics and social sciences to assess heterogeneous treatment effects across multiple regions or policy interventions \citep{anderson2008multiple}.

One fundamental question in multiple testing is how to design appropriate statistical decision procedures that control the inflation of false positives induced by multiple comparisons while simultaneously maximizing statistical power. To answer this question, numerous statistical procedures have been developed, such as the Benjamini--Hochberg (BH) procedure and its variants. These procedures are typically based on \(p\)-values. For example, the BH method first ranks the \(p\)-values in ascending order and then rejects all null hypotheses whose \(p\)-values fall below a critical threshold. With an appropriate choice of threshold, the BH procedure can effectively control the false discovery rate (FDR) while maintaining strong statistical power under certain scenarios \citep{benjamini1995controlling}. Owing to their favorable statistical properties, \(p\)-value-based multiple testing procedures have been widely adopted in practice, including in high-throughput drug screening, where they are used to prioritize active compounds \citep{prummer2012hypothesis}.

However, in modern scientific research, relying solely on \(p\)-values for multiple testing has clear limitations and may not adequately serve the purposes of scientific discovery or align with real-world decision making \citep{ruberg2019inference}. This is because \(p\)-values primarily reflect the strength of statistical evidence (signal strength). In modern scientific research and real-world decision making across a wide range of fields—including genomics, clinical trials, economics, and social sciences—practitioners typically require a holistic evaluation that integrates statistical evidence with multiple practical and domain-specific considerations, such as sample size, safety, generalizability, interpretability, and even preferences from domain experts or large language models (LLMs) \citep{tanniou2016subgroup}. For example, in disease mechanism studies, researchers hope to use gene functional labels (such as whether they are associated with known disease-causing genes) to flexibly assign different research weights to different genes \citep{tranchevent2011guide}. When such additional considerations are taken into account, directly applying classical \(p\)-value-based multiple testing frameworks cannot (1) prioritize hypotheses with high value and (2) maximize power weighted by the real-world importance of each hypothesis, potentially leading to practically suboptimal findings not well aligned with real-world scientific objectives or human decision-making procedures.

An important motivating example of this paper is the subgroup analysis of panitumumab in the treatment of metastatic colorectal cancer. Traditional \(p\)-value-based multiple testing methods preferentially flag small subgroups with extremely significant \(p\)-values (Figure~\ref{fig:realdata2} and the supplementary figure in \SuppRealDataUserWeight). In contrast, larger, clinically important subgroups, such as the wild-type KRAS subgroup, may rank lower or even be missed. Indeed, the wild-type KRAS subgroup was ultimately confirmed by regulatory agencies as an effective subgroup because of its stable and generalizable treatment effects and strong regulatory evidence. The possible explanation for the above discrepancy and inconsistency with the real-world scientific decisions is that in subgroup analysis, relying solely on \(p\)-values, subgroups with large sample sizes and clinical significance are often overwhelmed by a large number of subgroups with smaller sample sizes but extremely small $p$-values \citep{luo2023inference}. Missing subgroups with larger patient populations, stronger generalizability, and higher alignment with real-world evidence will hinder the process of drug regulatory approval and limit the potential economic and social benefits. Therefore, a new multiple testing framework is desired to better prioritize hypotheses with high practical value and  better align with the real-world decision making process.

\begin{figure}[htbp]
    \centering
    \includegraphics[width=0.75\linewidth]{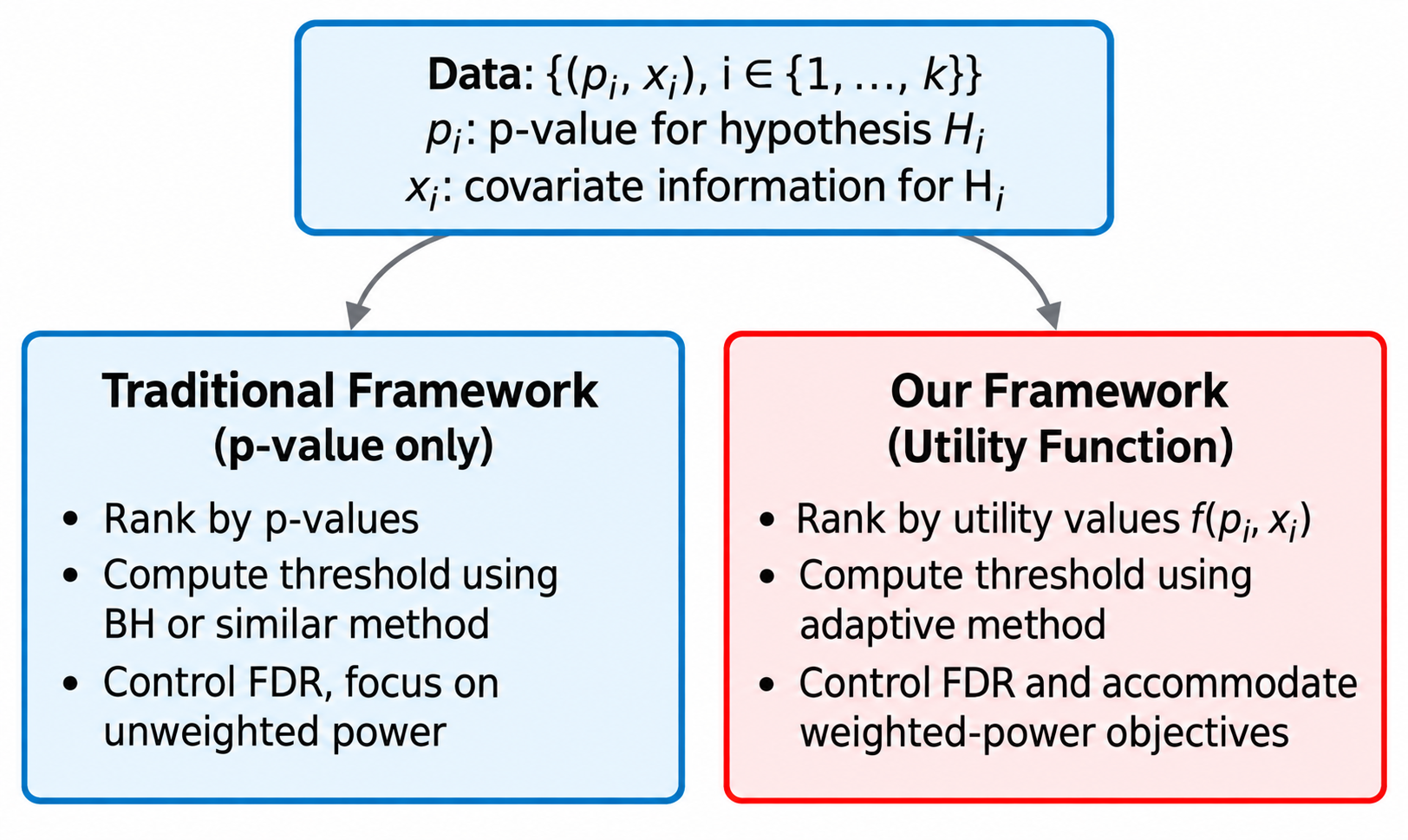}
    \caption{Classical \(p\)-value based multiple hypothesis testing framework versus the proposed utility-based multiple hypothesis testing framework.}
    \label{fig:fig1}
\end{figure}

To address the shortcomings of traditional \(p\)-value-based multiple hypothesis testing frameworks, we propose a utility-based ranking and rejection framework that integrates domain knowledge with signal strength. The proposed utility-based framework is more aligned with the real-world decision making procedure and can prioritize rejecting scientifically more important hypotheses even when their \(p\)-values are not the smallest. Specifically, the proposed framework will explicitly incorporate covariates into a utility function, rank hypotheses in ascending order of their utility values rather than by \(p\)-values alone, select a cutoff, and reject all null hypotheses whose utility values are at or below that cutoff. In practice, the utility function may be prespecified by domain experts or learned from data, possibly as a black-box scoring rule. Moreover, the precise numerical values of the utilities are of secondary importance, because the proposed framework primarily relies on the ranking and relative ordering induced by the utility values. In practice, compared with the classical one, the proposed framework can help make more scientifically relevant discoveries as illustrated in Figure \ref{fig:fig1}. Take the aforementioned subgroup analysis of the panitumumab study as an example. The  utility-based framework enables us to reject the wild-type KRAS subgroup, the regulatory-approval benchmark missed by the \(p\)-value method under the same FDR control (Figure~\ref{fig:realdata2} and the supplementary figure in \SuppRealDataUserWeight).

Although the utility-function-based multiple hypothesis testing framework can naturally incorporate important covariates and offers significant potential advantages in modern scientific research, it also faces three key theoretical and practical challenges that need to be addressed. The first is validity: how to strictly control the false discovery rate (FDR) under an arbitrary utility function. Under the null hypothesis, the utility function is generally no longer uniformly distributed on $[0,1]$, rendering traditional \(p\)-value-based FDR control methods inapplicable and unable to guarantee the validity of the framework. The second is optimality: how to select an optimal utility function to maximize a prespecified weighted power. Existing methods lack a formal procedure to derive such an optimal utility, which limits the practical guideline for the framework. The third is interpretability: how to provide a statistically meaningful interpretation for any given utility function. Many commonly used intuitive utility forms in practice have received little systematic discussion regarding their implicit statistical objectives, thereby weakening the interpretability of the utility-based approach. The lack of validity, optimality and interpretability may hinder the further use of the utility-based framework and the better alignment between multiple testing and real-world human decision making.

To bridge the gap, we develop novel statistical methodologies and theories to establish a valid, optimal, and highly interpretable utility-based framework for multiple hypothesis testing. First, we develop a mirror-based procedure to control FDR when hypotheses are ranked by a utility function, ensuring the validity of the framework. Second, we provide a principled approach to constructing an optimal utility function, which maximizes a user-specified weighted power under a two-group working model, justifying the optimality of the framework. Third, we establish an inverse characterization of the utility function, which shows what kind of weighted powers the common intuitive utilities implicitly maximize through conditional order-preserving transformations, conferring statistical interpretations for the framework. With the established validity, optimality and interpretability, the proposed utility-based framework can be used broadly in practice. In particular, the proposed framework can help human decision making in two interconnected paths as illustrated in Figure~\ref{fig:placeholder}, where users provide a ranking of the hypotheses or preference of the hypothesis, and the proposed framework returns statistically significant discoveries, an optimal utility or ranking interpretation. The results can then guide users in retaining or adjusting the utility, ranking, weight function, or choice of path in subsequent iterations, until scientific discoveries or real-world decisions are concluded.

Several multiple testing protocols are related to, yet substantially different from, the proposed utility-based framework. The first category consists of classical multiple testing procedures that rely solely on signal-strength statistics, such as \(p\)-values \citep{benjamini1995controlling}, q-values \citep{storey2002direct}, and e-values \citep{wang2022false}. These methods are widely used in genomics, proteomics, and drug screening, and bearing good statistical properties in practice. However, their decision and optimization objectives mainly focus on the signal strength itself, without incorporation of external information, such as sample size, biological priors and regulatory value, into their decision making procedures. The second category covers covariate-assisted FDR methods which threshold or reweight \(p\)-values \citep{genovese2006false,xia2020gap,ignatiadis2021covariate,lei2018adapt,zhang2022covariate} or other test statistics, such as knockoff and z-value \citep{ren2023knockoffs,zhang2026improve,zhao2025false,leung2022zap}, with covariates. These methods typically utilize the external information into the rejection procedure, improving unweighted detection power while preserving FDR in multiple testing \citep{lei2016power,qin2023unified,gui2026adaptive}. However, they still operate on \(p\)-values directly and the covariate is typically used to learn or adjust weights or adaptively threshold \(p\)-values. This is substantially different from the utility-based framework considered in this paper, where the covariates are incorporated into a utility function of arbitrarily monotone form and hypotheses are ranked and rejected by the utility directly. The third category includes methods maximizing weighted power or controlling weighted FDR under certain modeling assumptions \citep{benjamini2017weighted,schnell2023controlling,basu2018weighted,gang2026ranking}. These methods incorporate the covariates into the decision and optimization criteria, prioritizing high-value hypotheses \citep{gui2026acs,nair2025diversifying}. However, similar to the covariate-assisted FDR methods, they typically operate directly on $p$-values or control FDR in the marginal sense. On the contrary, the paper studies a new framework ranking utility directly and achieves standard FDR control.

The contributions of this paper are threefold. First, we introduce a utility-based multiple testing framework that integrates statistical evidence, auxiliary covariates, and practical priorities into the rejection rule. Hypotheses are ranked and rejected by utility rather than by \(p\)-values alone, aligning the rejection rule more closely with real-world human decision making. Second, we establish theoretical guarantees for the framework by controlling the standard FDR under the stated conditions, with finite-sample control for fixed non-random utility functions and asymptotic control for data-dependent utility functions. Third, we provide practical guidance for constructing and interpreting utility functions. As illustrated in the decision flowchart in Figure~\ref{fig:placeholder}, the optimality results guide utility construction from specified weights, while the interpretability results identify the weighted-power objectives maximized by the intuitive utilities considered after suitable transformations.

The remainder of this paper is organized as follows. Section~2 introduces the problem setup and the proposed utility-based framework. Section~3 develops the methodology and theory for validity, optimality, and interpretability. Section~4 presents the simulation study, and Section~5 applies the proposed framework to the panitumumab trial data. Section~6 concludes with a discussion. Proofs, additional technical details, and supplementary analyses are provided in the Supplementary Material.

\section{Problem Setup and Proposed Framework}
\label{sec:problem-setting}

In this section, we first introduce the problem setup and review the classical \(p\)-value-based framework and its limitations in Section~\ref{sec:21}. In Section~\ref{sec:22}, we then present the proposed utility-based framework, in which hypotheses are ranked and rejected according to utility values that incorporate both statistical evidence and covariate information. We also outline the challenges concerning validity, optimality, and interpretability and describe two interconnected paths for using the framework, starting from either a prespecified utility function or a user-specified weighted-power objective in Section~\ref{sec:22}.

\subsection{Problem Setup and Classical $P$-value-based Framework}
\label{sec:21}

Let $[k]$ denote the set $\{1, \ldots, k\}$. We consider the multiple testing problem with $k$ hypotheses $H_i$, $i \in [k]$. Let $H_i = 0$ and $H_i = 1$ indicate the null and alternative hypotheses, respectively, and denote by $\mathcal{H}_0 = \{i : H_i = 0\}$ the set of true null hypotheses. For each hypothesis $H_i$, we observe a scalar $p$-value $p_i$ and a $q$-dimensional covariate vector $x_i \in \mathbb{R}^q$. The $p$-value $p_i$ is computed from the data and reflects the strength of evidence against $H_i$, while $x_i$ contains additional information associated with $H_i$ beyond signal strength, capturing regulatory or practical considerations such as subgroup sample size, biomarker characteristics, or clinical priority. We treat \(x_i\) as a random variable and allow the distribution of \(p_i\) to depend on \(x_i\). When referring to a generic hypothesis, we use \((H,P,X)\) for its hypothesis indicator, \(p\)-value, and covariate vector. To address false discoveries in multiple testing, we aim to control the false discovery rate (FDR) at a prespecified level $\alpha$, that is,

\begin{equation}
\label{eq:standard-fdr}
\mathrm{FDR}(\mathcal{R}) = \mathbb{E}[\mathrm{FDP}] = \mathbb{E}\left[\frac{V}{|\mathcal{R}|\vee1}\right] \leq \alpha,
\end{equation}
where $\mathrm{FDP} = V / (|\mathcal{R}|\vee1)$ denotes the false discovery proportion, $\mathcal{R} = \{i : H_i \text{ is rejected}\}$ is the rejection set, $V = |\mathcal{R} \cap \mathcal{H}_0|$ is the number of false rejections, and $|\mathcal{R}|$ is the total number of rejections.

In multiple testing, \(p\)-values play a central role in controlling false discoveries. Classical procedures, such as the Benjamini--Hochberg method, determine a rejection threshold based on the ordered \(p\)-values. Extensions of this approach include the \(q\)-value method \citep{storey2002direct}. These procedures share a common feature: the rejection rule is ultimately determined by the ranked, possibly adjusted, \(p\)-values. Specifically, the rejection set takes the form
\[
\mathcal{R}_\alpha = \{i : p_i \leq t_\alpha\},
\]
where \(t_\alpha\) is an \(\alpha\)-dependent threshold.
Such procedures are naturally aligned with unweighted power
and are widely used in practice.

However, the classical rejection set \(\mathcal{R}_{\alpha}=\{i:p_i\leq t_{\alpha}\}\) imposes two restrictions on the $p$-value based framework that are undesirable in real-world scientific discoveries. First, the \(p\)-value based framework induces a priority ordering that is completely determined by the \(p\)-values:
\[
p_i<p_j \quad \Longrightarrow \quad i \text{ is rejected ahead of } j.
\]
This rule cannot reject hypothesis $i$ ahead of hypothesis $j$ when
\[
p_i \gtrsim p_j
\quad \text{and} \quad
x_i \succ x_j ,
\]
where \(\succ_{}\) denotes a preference order on the covariate space. That is, hypothesis \(i\) has only slightly weaker statistical evidence than hypothesis \(j\) but is much more desirable in terms of other factors, such as sample size, clinical relevance, biological plausibility, regulatory priority, or other domain-specific considerations. As an example, the panitumumab  case illustrates this limitation: a small subgroup may produce a significant or even more extreme \(p\)-value to overwhelm the other subgroups under the $p$-value based framework, while its practical relevance remains limited by sample size \citep{tanniou2016subgroup}. Second, the conventional power criterion treats all true discoveries as equally valuable, whereas in practice different hypotheses may have different values. Let $g(x_i)$ denote a nonnegative weight determined by the covariate. We define the weighted power of a rejection set \(\mathcal{R}\) as
\begin{equation}
\label{eq:weighted-power-set}
Pow_g(\mathcal{R}) = \frac{\mathbb{E}\Bigl[ \sum_{i \in \mathcal{R}} g(x_i) \mathbf{1}\{H_i = 1\} \Bigr]}{\mathbb{E}\Bigl[ \sum_{i=1}^k g(x_i) \mathbf{1}\{H_i = 1\} \Bigr]}.
\end{equation}
When $g(x)\equiv1$, this criterion reduces to unweighted power, treating all true discoveries as equally valuable. The $p$-value-based framework generally cannot optimize the weighted power desired in practice because it does not incorporate the covariate $x_i$ into the decision procedure.

\subsection{Proposed Utility-Based Framework and Challenges}
\label{sec:22}

In this subsection, to address the challenges of the classical $p$-value based framework detailed in Section \ref{sec:21}, we propose a novel utility-based ranking and rejection framework that combines \(p\)-values with covariate-informed practical priorities. We then identify and discuss three methodological challenges of the utility-based framework concerning validity, optimality, and interpretability. Finally, we describe the potential use of the utility-based framework in real-world human decision scenarios.

We define a utility function \(f(p_i, x_i)\) that integrates signal strength (the $p$-value) with practical and regulatory covariates \(x_i\) (e.g., subgroup sample size, biological plausibility, clinical priority). Without loss of generality, we assume \(f:(0,1)\times\mathbb{R}^q\to\mathbb{R}\) is strictly monotone increasing in \(p_i\) for any fixed \(x_i\), and a smaller utility value indicates a higher preference in the rejection procedure of the multiple hypothesis testing. Endpoint values at \(p=0\) and \(p=1\) are understood as one-sided limits, possibly infinite. The monotonicity of $f$ is satisfied by many intuitive forms such as \(f(p,x)=p/g(x)\) with positive \(g(x)\), or \(f(p,x)=\log(p)+h(x)\), where \(h(x)\) is arbitrary. Consequently, the framework ranks all hypotheses in increasing order of their utility values \(f(p_i,x_i)\) and rejects hypotheses according to
\begin{equation}
\label{eq:utility-rejection-set}
\mathcal{R}_f(c) = \{i : f(p_i,x_i) \leq c\},
\end{equation}
where the cutoff \(c\) is chosen so that the FDR is controlled at the prespecified level \(\alpha\).

The utility function \(f\) may be specified a priori by the researcher, learned from the data, or even treated as a black-box scoring rule. Moreover, the numerical value of \(f(p_i,x_i)\) itself is secondary; what matters for the testing procedure is the ordering it induces among hypotheses. This rank-based decision rule is consistent with common real-world decision making processes, where candidate subgroups or hypotheses are evaluated by scores or even ranked directly for selection or rejection \citep{baran2018multi,chisholm2022multi}. The proposed utility-based framework naturally addresses the two limitations of classical multiple testing procedures by flexibly incorporating additional factors \(x_i\) into the decision process. First, by ranking hypotheses through the utility function \(f(p_i,x_i)\), the framework allows hypotheses with greater practical importance to be prioritized and rejected earlier. Second, by making decisions directly on the basis of \(f(p_i,x_i)\), the framework provides a principled way to maximize power weighted by the practical importance encoded in \(x_i\).

Despite these advantages, there are three methodological and theoretical challenges which may hinder the further adoption of the framework. First, a general utility score is not necessarily a valid \(p\)-value, so standard \(p\)-value-based procedures cannot be applied directly while retaining FDR control. Second, it is unclear how to construct a utility function that reflects user-specified preferences and maximizes the corresponding weighted power. Third, when an intuitive utility function or ranking rule is considered, the statistical objective implicitly represented by the resulting ranking is generally unknown. The above issues concern the validity, optimality and interpretability of the utility-based framework, respectively, and will be studied and addressed in Section~\ref{sec:methodology}.

\begin{figure}
    \centering
    \includegraphics[width=0.75\linewidth]{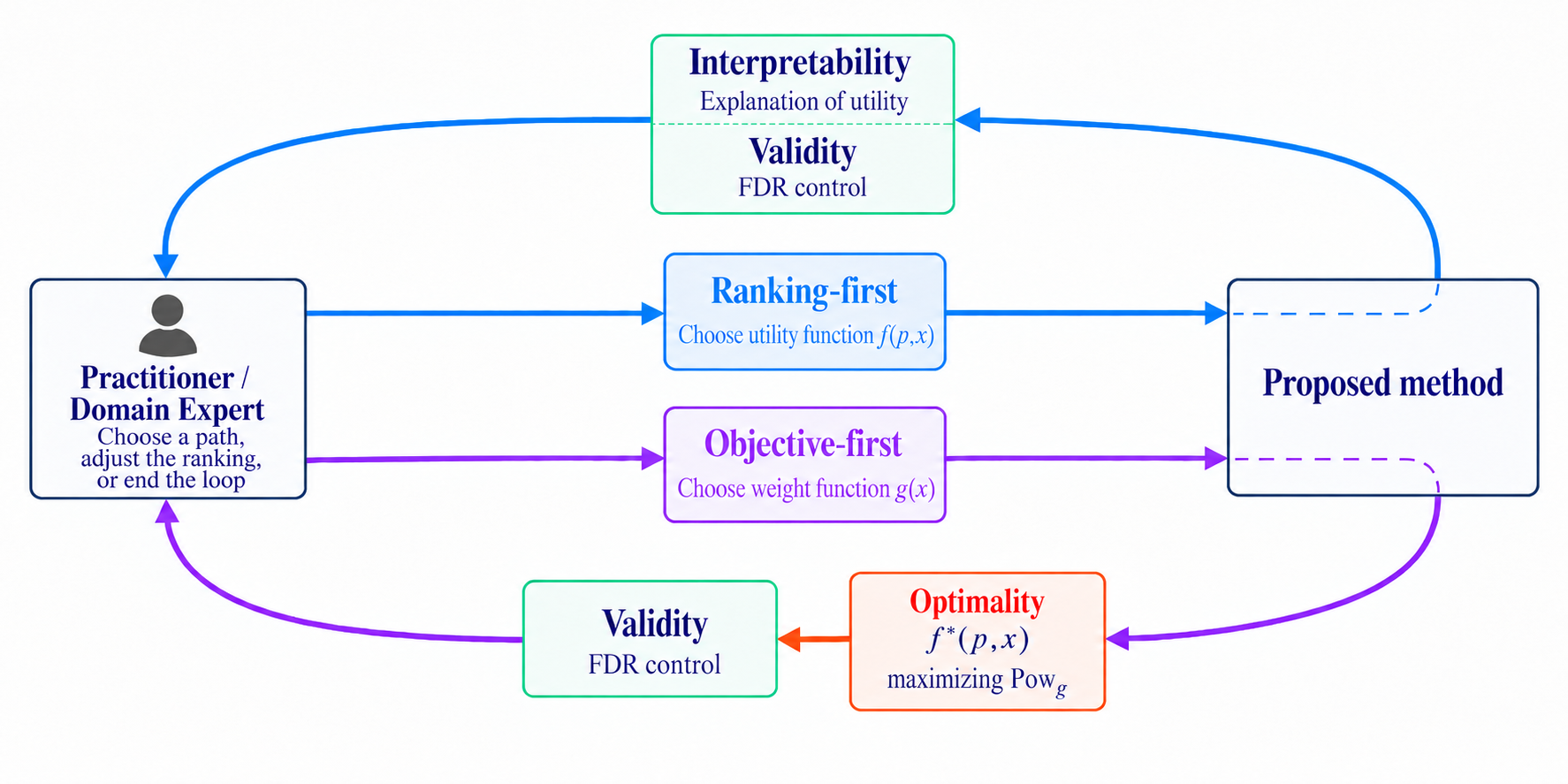}
    \caption{Two interconnected paths for using the utility-based multiple testing framework to achieve better human-machine alignment. The feedback arrows guide practitioners in retaining or adjusting their choice of path, function or ranking of hypotheses.}
    \label{fig:placeholder}
\end{figure}

Subject to the successful address of the challenges, the proposed utility-based multiple testing framework can be incorporated into real-world human decision-making procedures and used through two interconnected paths as illustrated in Figure~\ref{fig:placeholder}. First, when users specify a utility \(f(p,x)\) or rank the hypothesis directly, the proposed framework can return the user the significant discoveries with FDR guarantees and the statistical interpretation of the ranking or the utility the user considers. Second, when users specify a weight function \(g(x)\) reflecting the practical value of discoveries, the proposed framework can provide them with the corresponding optimal utility \(f^*(p,x)\), which maximizes the user-specified weighted power, and return the significant discoveries with FDR control. These two paths can be inter-connected and even iterative to achieve human-machine alignment. Specifically, users can assess the discovery results, the optimal utility and the weighted-power interpretation and decide whether to retain or adjust their choices. They may revise the utility, ranking or weight function and the proposed framework can update the significant discoveries, a new optimal utility, or relevant interpretations.

\section{Methodology and Theory}
\label{sec:methodology}

In this section, we first develop a mirror-based FDR-control procedure and establish its theoretical guarantees in Section~\ref{sec:fdr-control}. We then derive an optimal utility function for maximizing user-specified weighted power under a two-group working model and provide statistical interpretations for intuitive utility forms through their connections to weighted-power objectives in Sections~\ref{sec:optimal-utility} and \ref{sec:interpretability-utility} respectively.

\subsection{Validity: Control FDR for Arbitrary Utility Functions}
\label{subsec:fdr-control}
\label{sec:fdr-control}

 In this section, we establish the validity of the proposed utility-based framework. In Section \ref{sec:22}, the ranking and rejection of hypotheses are allowed to depend on both statistical evidence and covariate information via a utility function, so that discoveries can be better aligned with real‑world human-decision procedures. However, regardless of how the utility is constructed, we need to ensure the discoveries selected by utilities remain statistically valid. This can be challenging because the utility’s null distribution may be non‑uniform. Here, based on the mirror principle, we develop an FDR-control procedure for multiple testing when hypotheses are ranked by any given or estimated utility function.

Specifically, our goal is to select a cutoff \(c\) for the utility-based rejection set \(\mathcal R_f(c)\) defined in
Eq.~\eqref{eq:utility-rejection-set}
such that
\[
\mathrm{FDR}\bigl(\mathcal R_f(c)\bigr)
=
\mathbb E\left[
\frac{
|\mathcal R_f(c)\cap\mathcal H_0|
}{
|\mathcal R_f(c)|\vee1
}
\right]
\leq\alpha.
\]
Here, the main challenge is that a general utility score \(f(p_i,x_i)\) is not itself a valid \(p\)-value: it is not necessarily super-uniform under the null and is typically not restricted to \([0,1]\). For example, when \(f(p_i,x_i)=p_i/x_i\) and \(x_i\) denotes subgroup sample size, the null distribution of the utility score is \(\mathrm{Uniform}(0,1/x_i)\), which explicitly depends on \(x_i\). Therefore, applying standard \(p\)-value-based procedures such as the
Benjamini--Hochberg linear step-up procedure directly to utility scores does
not in general guarantee FDR control; a diagnostic simulation illustrating
this issue is provided in \SuppBHDiagnostic.

To address the issue of utility's non-uniform null distribution, we construct a data-adaptive cutoff \(c^*\) for an arbitrary monotone utility function, which can be either predefined or estimated from the data, in Eq.~\eqref{eq:utility-rejection-set} to control FDR at the prespecified level \(\alpha\in(0,1)\). The key idea is to adopt the mirroring principle and estimate the FDP directly for the utility-based rejection set rather than treating utility scores as \(p\)-values. Specifically, our procedure selects $c^*$ in three steps as follows. First, we calculate the observed utility values \(\{f(p_i, x_i)\}_{i=1}^k\) and the mirrored utility values \(\{f(1-p_i, x_i)\}_{i=1}^k\) for all \(k\) hypotheses, rank the observed utility values in ascending order, and use the observed and mirrored values to construct a conservative FDP estimator for each candidate cutoff \(c\). In particular, we compute the mirrored scores \(f(1-p_i,x_i)\) using the same utility function as the observed scores and use their count at or below \(c\) to estimate false rejections in \(\mathcal R_f(c)\) under the conditions stated below. We thus define \begin{align} \widehat{\mathrm{FDP}}(c) \triangleq \frac{1 + \sum_{i=1}^k \mathbf{1}\{f(1-p_i, x_i) \leq c\}}{1 \vee \sum_{i=1}^k \mathbf{1}\{f(p_i, x_i) \leq c\}}, \label{eq:FDP-estimator} \end{align} where the added 1 in the numerator ensures positivity and conservativeness, while the denominator uses the actual rejection count at \(c\). Second, we select the largest $c$ in \(\mathcal C=\{f(p_i,x_i):i=1,\ldots,k\}\) such that the estimated FDP does not exceed $\alpha$, and denote this cutoff by \(c^*\): \begin{align} c^* \triangleq \max\bigl\{ c\in\mathcal C : \widehat{\mathrm{FDP}}(c) \leq \alpha \bigr\}. \label{eq:c-star-def} \end{align} We set \(c^*=-\infty\) if no candidate is feasible. Third, we reject all hypotheses with utility scores $\leq c^*$ in order to reject as many hypotheses as possible while controlling the FDR. The procedure is summarized in Algorithm~\ref{alg:utility-fdr}.

\begin{algorithm}[!t]
\caption{FDR Control for the Utility-Based Framework}
\label{alg:utility-fdr}

\KwIn{\(p\)-values \(\{p_i\}_{i=1}^k\), covariates
\(\{x_i\}_{i=1}^k\), utility function \(f\), target FDR level
\(\alpha\)}

Compute \(u_i\gets f(p_i,x_i)\) for \(i=1,\ldots,k\)\;

Set \(\mathcal C\gets\{u_1,\ldots,u_k\}\)\;

Set
$c^*\gets
\max\{c\in\mathcal C:\widehat{\mathrm{FDP}}(c)\leq\alpha\},$

with \(c^*=-\infty\) if the set is empty\;

\Return \(\mathcal R=\{i:u_i\leq c^*\}\)\;

\end{algorithm}

This direct operation on the utility-based rejection set distinguishes the proposed procedure from existing covariate-assisted methods to control FDR. Procedures such as IHW \citep{ignatiadis2021covariate}, CAMT \citep{zhang2022covariate}, and AdaPT \citep{lei2018adapt} incorporate covariates mainly by learning weights, covariate-dependent thresholds, surrogate likelihood ratios, or iterative thresholding rules for \(p\)-values. These approaches are powerful, but they essentially use covariates in a soft-thresholding manner on the \(p\)-value, where \(x_i\) adjusts the weighting or thresholding rule rather than directly defining the decision. In contrast, our procedure uses covariates in a hard-thresholding manner on the utility: covariates enter directly into the decision rule through a monotone utility score \(f(p_i,x_i)\), which determines the ranking and rejection priority of hypotheses and mimics the human-decision procedure.  The cutoff-selection rule $f(p,x) \leq c$ is therefore designed specifically for this utility-based rejection set.  In contrast, the soft-thresholding methods are not directly applicable here due to the different problem formulations and roles of $x_i$, particularly when the utility functions are complex or even implicitly defined, such as those arising from optimization problems, neural networks or human ranking.

To justify Algorithm \ref{alg:utility-fdr}, we impose a standard regularity condition for the $p$-values as stated in Assumption~\ref{ass:regularity}, which ensures conditional independence and mirror-conservativeness and is similar to those used in the weighted and covariate-assisted multiple testing literature \citep{ignatiadis2016data,lei2018adapt}. Under Assumption~\ref{ass:regularity}, Theorem~\ref{thm:fdr-control} establishes finite-sample FDR control for fixed non-random utility functions, and asymptotic FDR control for estimated utility functions is established under the conditions in \SuppFDRProof. This extension is important for implementing the optimal utility construction and ranking analysis in Sections~\ref{sec:optimal-utility} and~\ref{sec:interpretability-utility} as well as the iterative paths in Figure \ref{fig:placeholder}, where the utility function or its transformation may be adjusted or estimated from data or human ranking.

\begin{assumption}[Regularity Conditions for FDR Control]
\label{ass:regularity}
Conditional on \(x_1,\ldots,x_k\), the null \(p\)-values are mutually independent, independent of the non-null \(p\)-values, and mirror conservative: for every \(i\in\mathcal H_0\) and \(0\leq a_1\leq a_2\leq 1/2\),
\[
\mathbb P\left(p_i\in[a_1,a_2]\mid x_1,\ldots,x_k\right)
\leq
\mathbb P\left(p_i\in[1-a_2,1-a_1]\mid x_1,\ldots,x_k\right)
\qquad\text{almost surely}.
\]
\end{assumption}

\begin{theorem}[FDR Control]
\label{thm:fdr-control}
Under Assumption~\ref{ass:regularity}, let \(f\) be fixed and non-random and let \(c^*\) be defined in Eq.~\eqref{eq:c-star-def}. If \(a_i(c^*)<1/2\) almost surely for every \(i\in\mathcal H_0\), where \(a_i(c)=\sup\{p\in[0,1]:f(p,x_i)\leq c\}\), then \(\mathrm{FDR}\bigl(\mathcal R_f(c^*)\bigr)\leq\alpha\) for every finite \(k\) and every \(\alpha\in(0,1)\).
\end{theorem}

We must note that unlike existing covariate-assisted methods whose guarantees are often tied to particular weighting or thresholding procedures, Theorem~\ref{thm:fdr-control} establishes FDR control directly for the utility-based rejection set \(\mathcal R_f(c^*)\) by estimating the FDP on the utility scale. Such theoretical results allow a flexible choice of arbitrary monotone utility function in multiple testing and directly establish validity for the proposed utility-based multiple testing framework.

\subsection{Optimality: Maximize Weighted Power via Utility}
\label{sec:solu2}
\label{sec:optimal-utility}

In this subsection, we establish the optimality of the proposed utility-based framework. The preceding subsection shows that, once a monotone utility function \(f(p_i,x_i)\) is specified, the mirror-based procedure can calibrate the corresponding rejection rule to control the false discovery rate (FDR), ensuring the statistical validity of the utility-based multiple testing framework. However, as illustrated in Figure~\ref{fig:placeholder}, a natural question users may ask is how to choose the utility function \(f(p_i,x_i)\) to support the objective-first path and maximize the weighted power, particularly when there is insufficient prior domain knowledge about the form of $f$. Answering this question can be challenging because such constrained optimization may not have general solutions. Here, under the two-group working model, we develop a principled approach to construct an optimal utility function \(f\) to maximize the weighted power defined by the user-specified weight function \(g(x)\).

Specifically, given a user-specified positive weight function \(g:\mathbb R^q\to\mathbb R^+\) and a prespecified FDR level \(\alpha\in(0,1)\), we aim to find a utility function \(f^*\) that maximizes the corresponding weighted power subject to the FDR constraint:
\begin{equation}
\max_f\ \mathrm{Pow}_g\bigl(\mathcal R_f(c)\bigr)
\quad\text{subject to}\quad
\mathrm{FDR}_{\mathrm{glob}}(f,c)\leq\alpha.
\label{eq:optimal-utility-objective}
\end{equation}
Here, \(\mathrm{FDR}_{\mathrm{glob}}\) denotes the population FDR criterion defined below under the Bayesian two-group working model. The weighted-power objective \(\mathrm{Pow}_g\) rewards the true discoveries according to their user-specified value \(g\). For example, when \(g(x)=x\) represents subgroup sample size, the objective gives greater reward to true discoveries in larger subgroups rather than simply maximizing the total number of rejected false nulls. When \(g\equiv1\), the objective reduces to the usual unweighted power. A challenge of solving Eq. \eqref{eq:optimal-utility-objective} is that the weighted-power objective depends on the unknown \(p\)-value distributions under the alternative, so we cannot directly evaluate Eq. \eqref{eq:optimal-utility-objective} and optimize weighted power without additional modeling assumptions. Similar difficulties arise in AdaPT \citep{lei2018adapt}, IHW \citep{ignatiadis2021covariate}, and ZAP \citep{leung2022zap}, where the construction of powerful testing rules also depends on unknown signal distributions.

To address this challenge, we introduce the Bayesian two-group model as a convenient working framework. The key idea is to formulate the weighted-power maximization in Eq. \eqref{eq:optimal-utility-objective} as a Neyman--Pearson-type constrained optimization under the two-group mixture model, characterize the optimal covariate-dependent threshold, and then express the resulting rejection rule in utility form. The Bayesian two-group model is commonly used in practice \citep{lei2018adapt} and here is used solely to derive and motivate an optimal utility function; the proposed FDR control procedure itself in Section \ref{sec:fdr-control}  does not rely on this model and remains valid regardless of model specification.

In particular, we postulate the two-group mixture
\[
H_i\mid x_i\sim\mathrm{Bernoulli}\{\pi_1(x_i)\},\qquad
p_i\mid H_i,x_i\sim
\begin{cases}
\mathrm{Uniform}(0,1), & H_i=0,\\
f_1(\cdot\mid x_i), & H_i=1,
\end{cases}
\]
where the covariates \(X_i\) are independently and identically distributed
and the alternative density \(f_1(\cdot\mid x)\) is non-increasing in \(p\).
The resulting mixture density is
\[
f(p\mid x)=(1-\pi_1(x))+\pi_1(x)f_1(p\mid x).
\]
For a generic random triple \((H,P,X)\) under this Bayesian working model, we define the population FDR criterion as \(\mathrm{FDR}_{\mathrm{glob}}(f,c)=\mathbb P\bigl(H=0\mid f(P,X)\leq c\bigr)\), with value zero when \(\mathbb P\{f(P,X)\leq c\}=0\). Under the two-group mixture, maximizing weighted power subject to this constraint in Eq.~\eqref{eq:optimal-utility-objective} yields an optimal rejection rule of the form
\begin{equation}
\operatorname{fdr}(p\mid x)
=\frac{1-\pi_1(x)}{f(p\mid x)}
\leq\frac{g(x)+\lambda\alpha}{g(x)+\lambda},
\label{eq:optimal-lfdr}
\end{equation}
where \(\operatorname{fdr}(p\mid x)\) is the conditional local false
discovery rate \citep{efron2001empirical,lei2018adapt}, and
\(\lambda>0\) is the Lagrange multiplier. The derivation is provided
in \SuppPreliminaries.

To obtain a tractable alternative density and express the optimal rule in Eq.~\eqref{eq:optimal-lfdr} into an optimal utility function \(f^*(p;x)\), we parameterize the alternative density \(f_1\) by a one-parameter exponential family
\[
f_1(p\mid\eta_i)=\exp\{\eta_iT(p)-B(\eta_i)\},\qquad
\mu_i=B'(\eta_i)=\mathbb E[T(p_i)\mid\eta_i].
\]
In the beta-mixture case used below, \(T(p)=-\log p\), \(\eta(\mu)=1-1/\mu\), and \(B(\eta)=A(\mu)=\log\mu\), so
\[
f_1(p\mid\mu_i)=\mu_i^{-1}p^{1/\mu_i-1},\qquad\mu_i>1,
\]
which is monotonically decreasing in \(p\) and commonly used as a flexible working model for alternative \(p\)-value densities. Moreover, following \citet{lei2018adapt}, we replace \(1-\pi_1(x)\) with \(f(1\mid x)\) in Eq. \eqref{eq:optimal-lfdr} to yield an identifiable rule. This approximation is reasonable because $f(1\mid x)-\{1-\pi_1(x)\}=\pi_1(x)/\mu(x)\geq0$ and $ \pi_1(x)/\mu(x)$ is typically small relative to \(1-\pi_1(x)\).

\begin{theorem}[FDR-Constrained Optimal Utility Function]
\label{thm:optimal}
Under the working framework specified above, let \(\mu(x)>1\) and \(\pi_1(x)\in(0,1)\) denote the true model parameter values. Then, for a prespecified FDR level \(\alpha\in(0,1)\) and a positive weight function \(g:\mathbb{R}^q\to\mathbb{R}^+\), an optimal utility function for Eq.~\eqref{eq:optimal-utility-objective} is given by
\[
f^*(p;x)=
\left(
\frac{(1-\alpha)\left(1+\mu(x)\frac{1-\pi_1(x)}{\pi_1(x)}\right)}
{p^{\frac{1-\mu(x)}{\mu(x)}}-1}
-\alpha
\right)\bigg/g(x).
\]
Moreover, there exists a cutoff \(c\) such that the rejection rule
\(f^*(p;x)\leq c\) maximizes the $Pow_g$ subject to the population FDR constraint.
\end{theorem}

Theorem~\ref{thm:optimal} identifies \(f^*\) as an optimal solution to Eq. \eqref{eq:optimal-utility-objective}. The explicit form of \(f^*(p;x)\) shows that the rejection priority is jointly determined by the user-specified value \(g(x)\), the probability of being non-null \(\pi_1(x)\), and the alternative signal strength \(\mu(x)\). Holding the \(p\)-value and the other quantities fixed, a larger \(\pi_1(x)\) yields a smaller utility value and thus a higher priority in the ascending utility ranking, reflecting a higher prior probability of being non-null. A larger \(g(x)\), reflecting greater discovery value, has the same effect when \(f^*(p;x)>0\). The parameter \(\mu(x)\) measures alternative signal strength: a larger \(\mu(x)\) makes smaller \(p\)-values more likely under the alternative. Moreover, Theorem~\ref{thm:optimal} proves that the rule by ranking hypotheses in ascending order of \(f^*\) is indeed globally optimal among all measurable rejection regions satisfying the population FDR constraint as stated formally in Supplementary Appendix~B.3. This helps distinguish the proposed method from the usual optimality results, which maximize weighted power via adaptive thresholding of $p$-values \citep{basu2018weighted}. In contrast, here, we express the weighted-power optimization result as an explicit ranking of the utility function \(f^*(p;x)\), enabling better alignment with real-world decision-making procedures. A detailed comparison with weighted multiple testing is provided in \SuppBasuSimulation.

In practice, we estimate the unknown parameters \(\pi_1(x)\) and \(\mu(x)\) using the EM procedure described in \SuppEM. We substitute these parameter estimates into the utility function \(f^*\) given in Theorem~\ref{thm:optimal} to obtain \(\hat f_k\), which is then used in Algorithm~\ref{alg:utility-fdr} to determine the rejection set. If priors are desired for parameter estimation, possible default choices include the Jeffreys prior \(p_J(\mu)\propto1/\mu\) for \(\mu\) (derived in \SuppJeffreysPrior) and either a \(\mathrm{Beta}(0.5,0.5)\) prior \citep{liang2010hidden} or a \(\mathrm{Beta}(1,1)\) prior \citep{liao2004mixture} for \(\pi_1(x)\).

Two remarks about validity and optimality are worth noting. First, the Bayesian two-group model is used to derive \(f^*\) and guide the choice of optimal utility, but is not required for the validity. Specifically, we can apply the proposed procedure in Section \ref{sec:fdr-control} to \(f^*\) and control the frequentist FDR regardless of whether the Bayesian model is correctly specified. Second, the optimality stated in Theorem \ref{thm:optimal} is subject to the Bayesian working model and threshold. Specifically, applying Algorithm \ref{alg:utility-fdr} leads to a threshold under the frequentist sense, which is usually close to but may not be exactly the same as the Bayesian one. If one wants to achieve the Bayesian optimality exactly, a Bayesian threshold method, such as the regional Bayesian FDR calibration discussed by
\citet[Section~5]{efron2001empirical}, should be adopted to choose $c$ for $f^*$, which controls FDR under the Bayesian sense; i.e.  \(\mathrm{FDR}_{\mathrm{glob}}\).

\subsection{Interpretability: Characterize Utility via Weighted Power}
\label{sec:solu3}
\label{sec:interpretability-utility}

In this section, we establish the interpretability of the proposed utility-based framework. In practice, researchers may directly use intuitive utility functions or ranking rules based on domain experience, clinical judgment, regulatory considerations, or other human-decision criteria. However, the statistical meaning of such experience-based priorities is not always clear, which can hinder the further adjustment or adoption of the utility-based framework. Therefore, as statisticians, we may ask what statistical objective, if any, is implicitly optimized by a given utility function or ranking rule. Answering such a question can be challenging as many intuitive utility functions are generally not written in the closed-form structure of the optimal utility \(f^*\), and their optimality cannot be read off directly. To address this issue, we apply conditional order-preserving transformations to the \(p\)-values under the two-group working model to connect commonly used intuitive utility functions with weighted-power-optimal forms and provide statistical interpretations for these utilities.

Specifically, within the Bayesian two-group mixture model framework introduced in Section~\ref{sec:optimal-utility}, we consider the inverse problem of whether a prespecified intuitive utility $f$ can be associated with a weighted-power maximization objective under an appropriate weight function \(g(x)\). We focus on simple forms such as ratio forms \(f(p,x)=p/x\) and additive forms \(f(p,x)=ax+p\), because they are transparent, easy to specify, and commonly used when practitioners combine statistical evidence with covariate information \citep{luo2023inference}. The main challenge is that the optimal utility \(f^*(p;x)\) in Theorem~\ref{thm:optimal} depends on \(p\) through the nonlinear term \(\{p^{(1-\mu(x))/\mu(x)}-1\}^{-1}\) and cannot in general be simplified to \(p/x\) or \(ax+p\) by choosing \(g(x)\) alone.

To address this challenge, we develop a transformation-based approach to interpreting commonly used intuitive utility functions. The key idea is to apply a conditional order-preserving transformation to the original \(p\)-value. Specifically, we consider the following two utility forms:
\begin{equation}
\label{eq:intuitive-utility-forms}
\begin{aligned}
f(p,x)&=m(x)n(p),
&&\text{multiplicative form},\\
f(p,x)&=m(x)+n(p),
&&\text{additive form},
\end{aligned}
\end{equation}
where \(m\) is a function of the covariate \(x\), and \(n\) is
a strictly increasing function of \(p\). In the multiplicative
form, we additionally require \(m(x)>0\).
We then construct a modified value \(\tilde p\) that is monotonically increasing in \(p\) for each fixed \(x\), so that the transformed utility \(f(\tilde p,x)\) aligns with the optimal utility maximizing the weighted power weighted by a corresponding weight function \(g(x)\). This construction is formalized in Theorem~\ref{thm:transformation}. Similar transformations may be extended to more general utility forms, and detailed derivations, including structural requirements and limitations of exact global order equivalence, are provided in \SuppMappingAnalysis.

\begin{theorem}[Transformations for intuitive utility forms]
\label{thm:transformation}
For the multiplicative and additive utility forms in
Eq.~\eqref{eq:intuitive-utility-forms}, define the transformation
and corresponding weight by
\[
\bigl(\tilde p,g(x)\bigr)
=
\begin{cases}
\left(
n^{-1}\!\left(\mathcal{T}(p,x)-\alpha\right),
\;\dfrac{1}{m(x)}
\right),
& \text{multiplicative form},\\[6pt]
\left(
n^{-1}\!\left(\log\{\mathcal{T}(p,x)-\alpha\}\right),
\;\exp\{-m(x)\}
\right),
& \text{additive form}.
\end{cases}
\]
where
\[
\mathcal{T}(p,x)
=
\frac{
(1-\alpha)\left(1+\mu(x)\frac{1-\pi_1(x)}{\pi_1(x)}\right)
}{
p^{\frac{1-\mu(x)}{\mu(x)}}-1
}.
\]
Under the regularity conditions stated in \SuppTransformationProof, \(p\mapsto\tilde p\) is strictly increasing for each fixed \(x\), and \(f(\tilde p,x)\) maximizes \(\mathrm{Pow}_g\) in Eq.~\eqref{eq:weighted-power-set}.
\end{theorem}

\begin{figure}[htbp]
    \centering
    \includegraphics[width=0.8\linewidth]{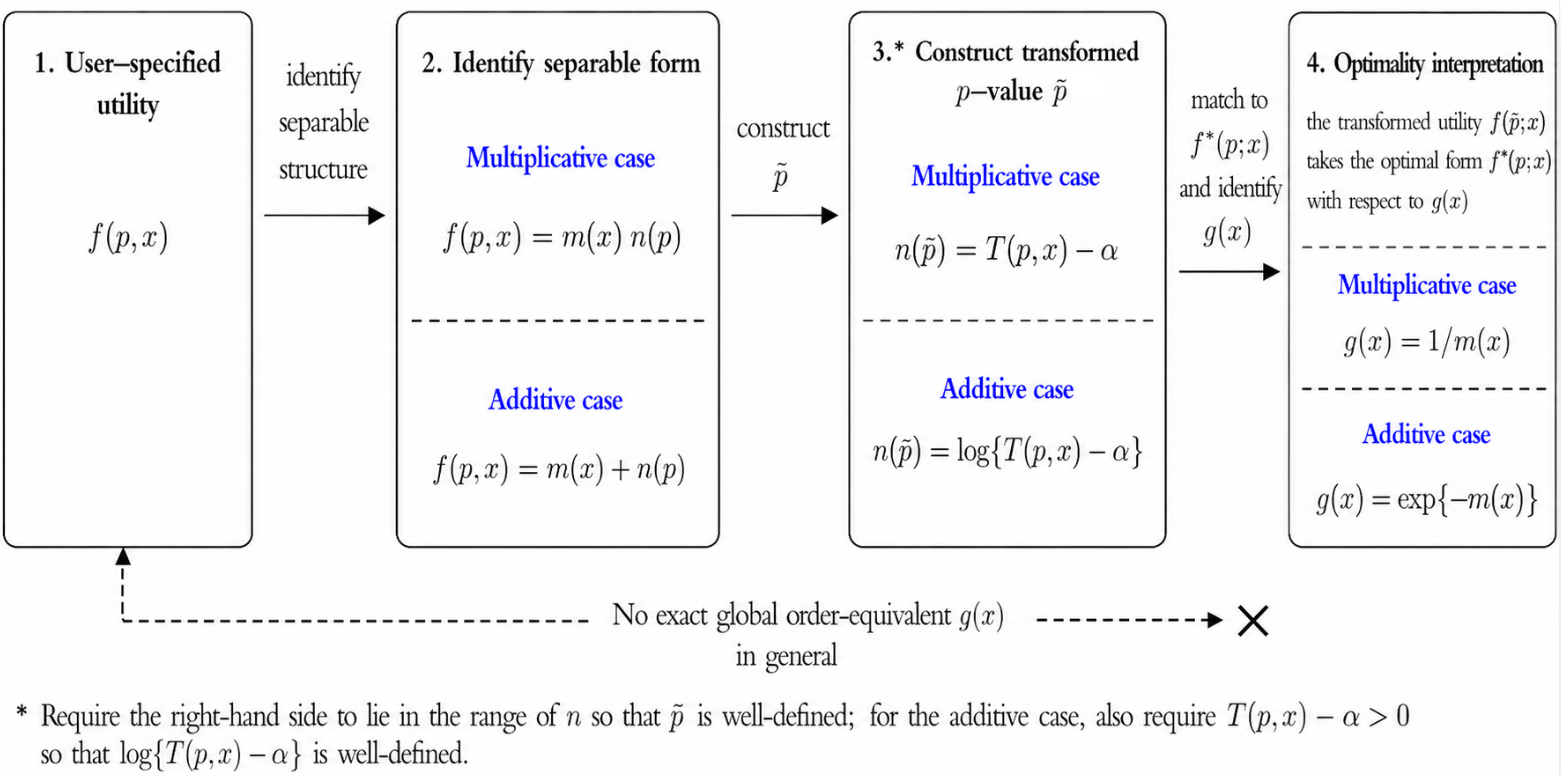}
    \caption{Reverse characterization of intuitive utility functions through decomposition and \(p\)-value transformation. The dashed arrow indicates that intuitive utilities are not directly justified by weighted-power optimality without this intermediate step.}
    \label{fig:inverse_utility_flow}
\end{figure}

Theorem~\ref{thm:transformation} provides a simple interpretation of intuitive utility functions by showing that they can be connected to the optimal utility structure after a transformation of the \(p\)-value. Specifically, there exists an explicit weight function \(g(x)\) under which the transformed utility aligns with the optimal utility form. Figure~\ref{fig:inverse_utility_flow} summarizes this procedure and the proof of Theorem~\ref{thm:transformation} is provided in \SuppTransformationProof.

The proposed transformation preserves the relative ordering of statistical evidence conditional on \(x\): hypotheses with smaller \(p\)-values continue to receive more favorable transformed scores given the same \(x\). As \(p\) approaches 1, the transformed component becomes increasingly unfavorable, naturally down-weighting hypotheses with weak evidence. Although an exact inverse characterization of the original intuitive utility is generally infeasible as discussed in \SuppMappingAnalysis, our construction provides a conditional transformation-based interpretation. The transformed component preserves the core evidence and ordering at the conditional levels, and the ranking agrees with that generated by the original utility across broad regions as illustrated in \SuppMappingAnalysis. Therefore, our approach provides a principled link between practitioner-chosen utilities and weighted-power optimality, clarifying the statistical meaning of these utilities.

\paragraph{Illustrative example.}
As an illustrative example, consider the commonly used intuitive utility function
\(f(p_i,x_i)=p_i/x_i\) studied in \citet{luo2023inference}. We apply the following transformation to $ p_i $:
$$\tilde{p}_i = \mathcal{T}(p_i, x_i) - \alpha,$$
where
$$\mathcal{T}(p_i, x_i) = \frac{(1-\alpha)\left(1 + \mu(x_i)\frac{1-\pi_1(x_i)}{\pi_1(x_i)}\right)}{p_i^{\frac{1-\mu(x_i)}{\mu(x_i)}} - 1}.$$
This transformation is order-preserving in $ p_i $ for any fixed $ x_i $. By performing the above conditional order-preserving transformation on the original \(p\)-value, the intuitive utility function $ f(p_i, x_i) = p_i / x_i $ becomes approximately equivalent to $ f(\tilde{p}_i, x_i) = \tilde{p}_i / x_i $, and the latter aligns with the weighted-power-optimal utility form corresponding to the weight function $ g(x_i) = x_i $.

\section{Simulation}
\label{sec:simulation}

We evaluate the validity, optimality, and interpretability of the proposed framework through a primary simulation in which the user-specified preference weight depends only on the proportion covariate \(r_i\), using FDR, power, and weighted power. A complementary simulation in which the preference weight depends on both \(r_i\) and \(s_i\) is reported in \SuppTwoCovariateSimulation.

In each simulation run, we generate \(k=500\) hypotheses. For concreteness, we focus on a subgroup analysis context, with each hypothesis interpreted as a test for the significance of a treatment within a candidate subgroup. For subgroup \(i\), let \(x_i=(r_i,s_i)\), where \(r_i\sim\mathrm{Uniform}(0.01,0.99)\) is the target-subpopulation proportion and \(s_i\sim\mathrm{Uniform}(0.01,0.99)\) is the safety-related covariate. We generate the \(p\)-values following the two-group mixture model introduced in Section~\ref{sec:optimal-utility}:
\[
\begin{aligned}
H_i\mid s_i
&\sim \mathrm{Bernoulli}(\pi_{1i}),
\qquad
\mathrm{logit}(\pi_{1i})=2(0.5-s_i),\\
p_i\mid H_i=0
&\sim \mathrm{Uniform}(0,1),
\qquad
p_i\mid H_i=1,s_i
\sim
\mathrm{Beta}\left(\frac{1}{\mu_i},1\right),
\quad
\mu_i=2+2(1-s_i).
\end{aligned}
\]
Thus, a larger \(s_i\) corresponds to a lower non-null probability and weaker alternative signals.

We compare the following methods for different purposes: BH serves as a classical non-utility baseline; the optimal method evaluates the estimated weighted-power-maximizing utility score to examine the optimality; the intuitive method provides a simple \(g(x)\)-based preference construction without mixture-model quantities to assess the claimed interpretability; the constant-\(g\) method removes the user-specified weight from the optimal utility to assess the role of \(g(x)\); and the LLM method mimics the human-decision procedure and examines whether the proposed framework can accommodate black-box scores.

\begin{itemize}
\item \textbf{BH}: hypotheses are ranked by \(p\)-values, and the critical value is selected by the Benjamini--Hochberg procedure.
\item \textbf{Optimal}: hypotheses are ranked by increasing values of the  utility \(\hat f_k(p_i;x_i)\) defined in Section~\ref{sec:optimal-utility} with the user-specified weight \(g(x_i)=r_i\), and the critical value is selected by Algorithm \ref{alg:utility-fdr}.
\item \textbf{Intuitive}: hypotheses are ranked by increasing values of the intuitive utility \(f_{\mathrm{int}}(p_i,x_i)=p_i/r_i\), and the critical value is selected by Algorithm \ref{alg:utility-fdr}.
\item \textbf{Constant-\(g\)}: hypotheses are ranked by increasing values of the same plug-in utility construction as Optimal, but with \(g(x_i)=1\) in place of the real target weight \(g(x_i)=r_i\), and the critical value is selected by Algorithm \ref{alg:utility-fdr}.
\item \textbf{LLM}: hypotheses are ranked by increasing values of the scores generated by an LLM-based black-box scoring rule, and the critical value is selected by Algorithm~\ref{alg:utility-fdr}. The LLM is provided with the relevant task context. The exact prompts used in the two simulation studies are reported in \SuppLLMPrompts.
\end{itemize}

For each method, we report three evaluation metrics: ordinary power, FDR, and weighted power. Ordinary power is defined as the proportion of true alternatives that are rejected. FDR is estimated as the average false discovery proportion over repeated simulations. Weighted power is computed according to the user-specified weight \(g(x_i)=r_i\), so that discoveries with larger utility weights contribute more to the objective. We repeat the simulation over \(200\) inner replications for each nominal FDR level and evaluate seven FDR levels, \(\alpha=0.05,0.10,\ldots,0.35\).

\begin{figure}[!t]
    \centering
    \includegraphics[width=0.75\linewidth]{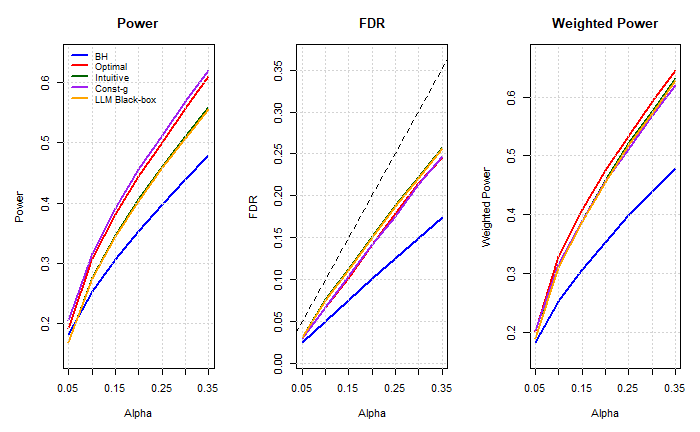}
    \caption{Empirical power, FDR, and weighted power for Simulation, in which the user-specified preference weight depends only on the proportion covariate, \(g_1(x_i)=r_i\). The dashed line in the FDR panel represents the nominal FDR level.}
    \label{fig:simulation_single}
\end{figure}

Figure~\ref{fig:simulation_single} reports the empirical power, FDR, and weighted power for Simulation. All methods maintain empirical FDR control across different nominal levels, suggesting the validity of the proposed utility-based framework. The proposed optimal utility-based method provides the strongest overall weighted-power performance among the methods based on analytically specified utility scores, particularly over the BH method and the constant-$g$ method, providing empirical support for the theoretical optimality of the proposed framework. The intuitive and constant-\(g\) variants also improve weighted power, with performance of the intuitive close to that of the optimal utility, providing empirical support for the claimed interpretability of the proposed framework with respect to weighted power maximization. The LLM-based scoring rule maintains FDR control and achieves performance close to the intuitive utility score, illustrating the potential use of the proposed method with black-box ranking rules when proportion is used as the sole preference covariate. The complementary study with the two-covariate preference weight \(g_2(x_i)=r_i s_i\), reported in \SuppTwoCovariateSimulation, yields similar conclusions for the analytically specified utility functions as well as black-box scores.

\section{Real Data}
\label{sec:realdata}

This section applies the proposed utility-based multiple testing framework to a real clinical-trial subgroup analysis using data from a panitumumab trial to demonstrate how it helps real-world decision making. The main analysis uses an LLM-generated weight function, while a complementary analysis based on a user-specified square-root weight is reported in \SuppRealDataUserWeight.

Panitumumab is a fully human monoclonal antibody directed against the epidermal growth factor receptor (EGFR) for the treatment of metastatic colorectal cancer (mCRC) \citep{van2007open}. Its efficacy in the overall mCRC population was insufficient to support regulatory approval. To rescue the trial, drug developers conducted a subsequent subgroup analysis, which identified the wild-type KRAS subgroup as a promising subgroup \citep{amado2008wild}. Subsequently, panitumumab was approved for the wild-type KRAS subgroup by the regulatory agency. It is clear that such a regulatory decision takes many factors into account beyond signal strength, such as subgroup size \citep{luo2023inference}. Here, we aim to use the panitumumab trial to demonstrate how the proposed utility-based framework is better aligned with real-world decision making compared with the classical p-value-based framework.

We analyzed data from the randomized phase III panitumumab trial reported by \citet{peeters2010panitumumab}, comparing panitumumab plus FOLFIRI with FOLFIRI alone. We focused on patients with an Eastern Cooperative Oncology Group (ECOG) performance status of $\geq 1$, yielding an analytic cohort of $N=435$. We extracted a prespecified collection of 31 candidate subgroups following the subgroup construction in \citet{luo2023inference}. Starting from the overall population, the subgroups were constructed recursively and hierarchically by splitting on KRAS status, gender, age, and metastatic-site burden, yielding \(1+2+4+8+16=31\) subgroup hypotheses; the complete tree is reported in \SuppRealDataTree. The primary endpoint was progression-free survival (PFS). For each subgroup, the treatment effect was quantified as the negative log hazard ratio, $-\log(\mathrm{HR})$, estimated from a Cox proportional hazards model, so that a positive value indicates a benefit for panitumumab plus FOLFIRI over FOLFIRI alone. A one-sided \(p\)-value was calculated for each subgroup to test the null hypothesis of no treatment benefit, defined as an effect \(\leq 0\).

To start with, we applied the classical BH procedure, which is p-value based. While the BH procedure identified some descendant subgroups, it failed to identify the wild-type KRAS subgroup, which was finally approved by the regulatory agency. The discrepancy between the statistical discovery and regulatory decision arises because BH ranks subgroups solely by their \(p\)-values and does not account for subgroup size or other clinical and regulatory considerations; consequently, smaller subgroups with stronger statistical signals may be prioritized over a larger and more practically meaningful subgroup, such as wild-type KRAS.

\begin{figure}[htbp]
    \centering
    \includegraphics[width=1\linewidth]{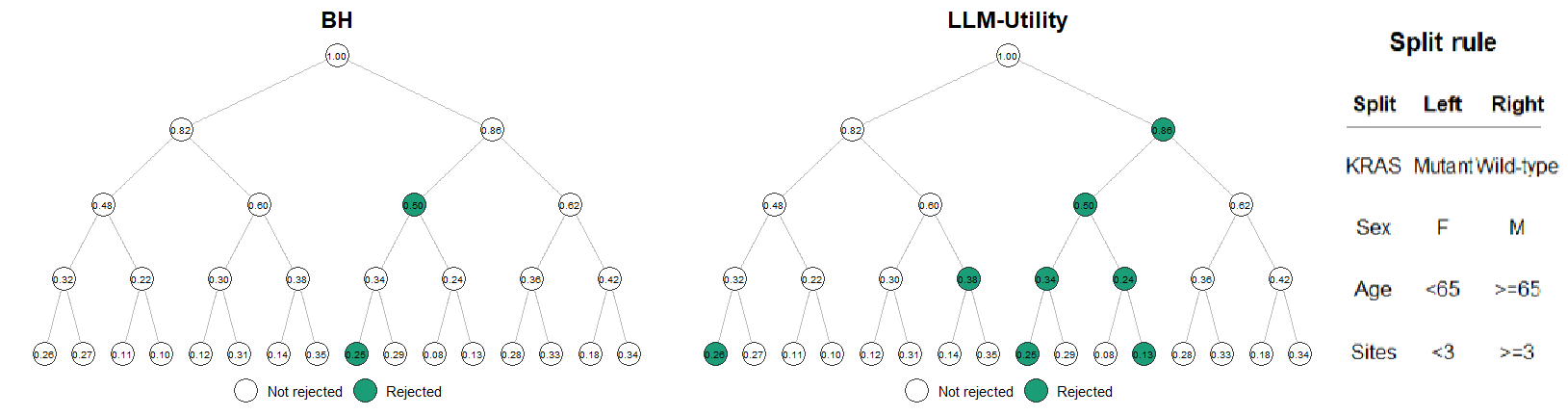}
    \caption{Hypotheses rejected by at least one method at $\alpha=0.25$ in the panitumumab trial data (ECOG $\geq 1$) when using the LLM-generated weight function.}
    \label{fig:realdata2}
\end{figure}

To incorporate regulatory, clinical, and practical priorities into subgroup selection, we consider using the proposed utility-based framework. Since the real regulatory preference is unavailable, we prompted ChatGPT 5.3 using subgroup-level information on sample size, KRAS status, gender, age, ECOG performance status, liver-metastasis proportion, and metastatic-site burden to generate preference scores. The scoring reflected population size and representativeness, biomarker and clinical relevance, and regulatory and market priority. Specifically, the LLM returned one positive priority score between 0 and 1 for each subgroup, and these scores were used directly as the weight function \(g(x)\); the full prompt, response, and weights are provided in \SuppLLMWeights. Using this LLM-generated \(g(x)\), we computed the plug-in utility based on Theorem~\ref{thm:optimal} under the beta-mixture working model using EM estimates and then applied the data-adaptive FDR control algorithm in Section~\ref{sec:fdr-control}. At FDR level \(\alpha=0.25\), the procedure rejected 8 out of 31 hypotheses, as shown in Figure~\ref{fig:realdata2}.

Figure~\ref{fig:realdata2} compares the hypotheses rejected by the Benjamini--Hochberg (BH) procedure and the proposed utility-based method with the LLM-generated weight function. The utility-based method identifies 8 subgroups, including the wild-type KRAS population and several of its descendants, whereas BH identifies some descendant subgroups but fails to identify the wild-type KRAS subgroup itself. These results illustrate how the proposed utility-based framework can incorporate externally specified subgroup priorities while applying the same FDR-control procedure, and be more aligned with real-world decision making procedures.

\section{Discussion}
\label{sec:discussion}

This paper proposed a utility-based multiple testing framework in which hypotheses are ranked by \(f(p_i,x_i)\) rather than by the \(p\)-values alone. The mirror-based cutoff controls the FDR for an arbitrary monotone utility function, and the derived optimal utility function maximizes user-specified weighted power under the two-group working model. In addition, by conditional transformation, we relate commonly used intuitive utility forms to weighted-power-optimal rules. Together, these components establish the validity, optimality, and interpretability and support the use of utility-based rejection rules in practice.

The value of the proposed framework comes from the fact that many scientific and real-world decisions are not made according to \(p\)-values or statistical significance alone. Practitioners, clinicians, and regulators often prioritize discoveries using human-decision criteria such as population impact, subgroup size, biological plausibility, clinical relevance, or regulatory importance, in addition to statistical significance. Classical \(p\)-value-based procedures operate on the \(p\)-value and therefore provide only limited ways to encode these priorities. In contrast, our framework operates directly on a utility function \(f(p_i,x_i)\), so that statistical evidence and covariate-dependent practical value are combined before the rejection rule is formed. This makes the procedure better aligned with how discoveries are prioritized in real-world human decision-making settings, while maintaining FDR control.

The current weighted-power criterion combines the contributions of individual true discoveries additively, using weights based on each subgroup's own characteristics. A useful extension would account for the joint value of overlapping subgroup discoveries, allowing the value of one discovery to depend on which other subgroups are also identified. Developing utility-based rejection rules for such objectives while maintaining FDR control is an important direction for future research.

\bigskip
\begin{center}
{\large\bf SUPPLEMENTARY MATERIAL}
\end{center}
\begin{description}
\item[Supplementary Material:] Appendices~A--L containing proofs, technical assumptions and details, additional simulation studies, a complementary real-data analysis, and LLM prompts and weights.
\end{description}

\noindent\textbf{Data availability statement.} Data from the panitumumab trial are available to approved users of Project Data Sphere (\url{https://doi.org/10.34949/0ws2-w454}).

\noindent\textbf{Disclosure statement.} The authors declare no competing interests.

\bibliographystyle{apalike}

\begin{thebibliography}{}

\bibitem[Amado et~al., 2008]{amado2008wild}
Amado, R.~G., Wolf, M., Peeters, M., Van~Cutsem, E., Siena, S., Freeman, D.~J.,
  Juan, T., Sikorski, R., Suggs, S., Radinsky, R., et~al. (2008).
\newblock Wild-type {KRAS} is required for panitumumab efficacy in patients
  with metastatic colorectal cancer.
\newblock {\em Journal of clinical oncology}, 26(10):1626--1634.

\bibitem[Anderson, 2008]{anderson2008multiple}
Anderson, M.~L. (2008).
\newblock Multiple inference and gender differences in the effects of early
  intervention: A reevaluation of the abecedarian, perry preschool, and early
  training projects.
\newblock {\em Journal of the American statistical Association},
  103(484):1481--1495.

\bibitem[Bang et~al., 2010]{bang2010trastuzumab}
Bang, Y.-J., Van~Cutsem, E., Feyereislova, A., Chung, H.~C., Shen, L., Sawaki,
  A., Lordick, F., Ohtsu, A., Omuro, Y., Satoh, T., et~al. (2010).
\newblock Trastuzumab in combination with chemotherapy versus chemotherapy
  alone for treatment of {HER2}-positive advanced gastric or gastro-oesophageal
  junction cancer (toga): a phase 3, open-label, randomised controlled trial.
\newblock {\em The Lancet}, 376(9742):687--697.

\bibitem[Baran-Kooiker et~al., 2018]{baran2018multi}
Baran-Kooiker, A., Czech, M., and Kooiker, C. (2018).
\newblock Multi-criteria decision analysis ({MCDA}) models in health technology
  assessment of orphan drugs—a systematic literature review. next steps in
  methodology development?
\newblock {\em Frontiers in Public Health}, 6:287.

\bibitem[Basu et~al., 2018]{basu2018weighted}
Basu, P., Cai, T.~T., Das, K., and Sun, W. (2018).
\newblock Weighted false discovery rate control in large-scale multiple
  testing.
\newblock {\em Journal of the American Statistical Association},
  113(523):1172--1183.

\bibitem[Benjamini and Cohen, 2017]{benjamini2017weighted}
Benjamini, Y. and Cohen, R. (2017).
\newblock Weighted false discovery rate controlling procedures for clinical
  trials.
\newblock {\em Biostatistics}, 18(1):91--104.

\bibitem[Benjamini and Hochberg, 1995]{benjamini1995controlling}
Benjamini, Y. and Hochberg, Y. (1995).
\newblock Controlling the false discovery rate: a practical and powerful
  approach to multiple testing.
\newblock {\em Journal of the Royal statistical society: series B
  (Methodological)}, 57(1):289--300.

\bibitem[Chisholm et~al., 2022]{chisholm2022multi}
Chisholm, O., Sharry, P., and Phillips, L. (2022).
\newblock Multi-criteria decision analysis for benefit-risk analysis by
  national regulatory authorities.
\newblock {\em Frontiers in medicine}, 8:820335.

\bibitem[Efron et~al., 2001]{efron2001empirical}
Efron, B., Tibshirani, R., Storey, J.~D., and Tusher, V. (2001).
\newblock Empirical bayes analysis of a microarray experiment.
\newblock {\em Journal of the American statistical association},
  96(456):1151--1160.

\bibitem[Gang et~al., 2026]{gang2026ranking}
Gang, B., Fu, L., James, G.~M., and Sun, W. (2026).
\newblock Ranking and selection in large-scale inference of heteroscedastic
  units.
\newblock {\em The Annals of Applied Statistics}, 20(1):789--808.

\bibitem[Genovese et~al., 2006]{genovese2006false}
Genovese, C.~R., Roeder, K., and Wasserman, L. (2006).
\newblock False discovery control with p-value weighting.
\newblock {\em Biometrika}, 93(3):509--524.

\bibitem[Gui et~al., 2026a]{gui2026acs}
Gui, Y., Jin, Y., Nair, Y., and Ren, Z. (2026a).
\newblock Acs: An interactive framework for conformal selection.
\newblock {\em Journal of the American Statistical Association},
  (just-accepted):1--60.

\bibitem[Gui et~al., 2026b]{gui2026adaptive}
Gui, Y., Small, D.~S., and Ren, Z. (2026b).
\newblock Adaptive discovery of effect modification in matched observational
  studies.
\newblock {\em arXiv preprint arXiv:2605.09741}.

\bibitem[Ignatiadis and Huber, 2021]{ignatiadis2021covariate}
Ignatiadis, N. and Huber, W. (2021).
\newblock Covariate powered cross-weighted multiple testing.
\newblock {\em Journal of the Royal Statistical Society Series B: Statistical
  Methodology}, 83(4):720--751.

\bibitem[Ignatiadis et~al., 2016]{ignatiadis2016data}
Ignatiadis, N., Klaus, B., Zaugg, J.~B., and Huber, W. (2016).
\newblock Data-driven hypothesis weighting increases detection power in
  genome-scale multiple testing.
\newblock {\em Nature methods}, 13(7):577--580.

\bibitem[Lei and Fithian, 2016]{lei2016power}
Lei, L. and Fithian, W. (2016).
\newblock Power of ordered hypothesis testing.
\newblock In {\em International conference on machine learning}, pages
  2924--2932. PMLR.

\bibitem[Lei and Fithian, 2018]{lei2018adapt}
Lei, L. and Fithian, W. (2018).
\newblock {AdaPT}: an interactive procedure for multiple testing with side
  information.
\newblock {\em Journal of the Royal Statistical Society Series B: Statistical
  Methodology}, 80(4):649--679.

\bibitem[Leung and Sun, 2022]{leung2022zap}
Leung, D. and Sun, W. (2022).
\newblock {ZAP}: Z z-value adaptive procedures for false discovery rate control
  with side information.
\newblock {\em Journal of the Royal Statistical Society: Series B (Statistical
  Methodology)}, 84(5):1886--1946.

\bibitem[Liang and Nettleton, 2010]{liang2010hidden}
Liang, K. and Nettleton, D. (2010).
\newblock A hidden markov model approach to testing multiple hypotheses on a
  tree-transformed gene ontology graph.
\newblock {\em Journal of the American Statistical Association},
  105(492):1444--1454.

\bibitem[Liao et~al., 2004]{liao2004mixture}
Liao, J., Lin, Y., Selvanayagam, Z.~E., and Shih, W.~J. (2004).
\newblock A mixture model for estimating the local false discovery rate in dna
  microarray analysis.
\newblock {\em Bioinformatics}, 20(16):2694--2701.

\bibitem[Luo and Guo, 2023]{luo2023inference}
Luo, Y. and Guo, X. (2023).
\newblock Inference on tree-structured subgroups with subgroup size and
  subgroup effect relationship in clinical trials.
\newblock {\em Statistics in Medicine}, 42(27):5039--5053.

\bibitem[Nair et~al., 2025]{nair2025diversifying}
Nair, Y., Jin, Y., Yang, J., and Candes, E. (2025).
\newblock Diversifying conformal selections.
\newblock {\em arXiv preprint arXiv:2506.16229}.

\bibitem[Peeters et~al., 2010]{peeters2010panitumumab}
Peeters, M., Price, T.~J., Cervantes, A., Sobrero, A.~F., Ducreux, M., Hotko,
  Y., Andr{\'e}, T., Chan, E., Lordick, F., Punt, C. J.~A., Strickland, A.~H.,
  Wilson, G., Ciuleanu, T.-E., Roman, L., Van~Cutsem, E., Tzekova, V., Collins,
  S., Oliner, K.~S., Rong, A., and Gansert, J. (2010).
\newblock Randomized phase iii study of panitumumab with fluorouracil,
  leucovorin, and irinotecan ({FOLFIRI}) compared with {FOLFIRI} alone as
  second-line treatment in patients with metastatic colorectal cancer.
\newblock {\em Journal of Clinical Oncology}, 28(31):4706--4713.

\bibitem[Prummer, 2012]{prummer2012hypothesis}
Prummer, M. (2012).
\newblock Hypothesis testing in high-throughput screening for drug discovery.
\newblock {\em Journal of biomolecular screening}, 17(4):519--529.

\bibitem[Qin et~al., 2023]{qin2023unified}
Qin, S., Gang, B., and Xia, Y. (2023).
\newblock A unified multiple testing framework based on rho-values.
\newblock {\em arXiv preprint arXiv:2310.17845}.

\bibitem[Ren and Candes, 2023]{ren2023knockoffs}
Ren, Z. and Candes, E. (2023).
\newblock Knockoffs with side information.
\newblock {\em The Annals of Applied Statistics}, 17(2):1152--1174.

\bibitem[Ruberg et~al., 2019]{ruberg2019inference}
Ruberg, S.~J., Harrell~Jr, F.~E., Gamalo-Siebers, M., LaVange, L., Jack~Lee,
  J., Price, K., and Peck, C. (2019).
\newblock Inference and decision making for 21st-century drug development and
  approval.
\newblock {\em The American Statistician}, 73(sup1):319--327.

\bibitem[Schnell, 2023]{schnell2023controlling}
Schnell, P.~M. (2023).
\newblock Controlling the false-discovery rate when identifying the subgroup
  benefiting from treatment.
\newblock {\em Clinical Trials}, 20(4):394--404.

\bibitem[Storey, 2002]{storey2002direct}
Storey, J.~D. (2002).
\newblock A direct approach to false discovery rates.
\newblock {\em Journal of the Royal Statistical Society: Series B (Statistical
  Methodology)}, 64(3):479--498.

\bibitem[Tanniou et~al., 2016]{tanniou2016subgroup}
Tanniou, J., Van Der~Tweel, I., Teerenstra, S., and Roes, K.~C. (2016).
\newblock Subgroup analyses in confirmatory clinical trials: time to be
  specific about their purposes.
\newblock {\em BMC medical research methodology}, 16(1):20.

\bibitem[Tranchevent et~al., 2011]{tranchevent2011guide}
Tranchevent, L.-C., Capdevila, F.~B., Nitsch, D., De~Moor, B., De~Causmaecker,
  P., and Moreau, Y. (2011).
\newblock A guide to web tools to prioritize candidate genes.
\newblock {\em Briefings in bioinformatics}, 12(1):22--32.

\bibitem[Van~Cutsem et~al., 2007]{van2007open}
Van~Cutsem, E., Peeters, M., Siena, S., Humblet, Y., Hendlisz, A., Neyns, B.,
  Canon, J.-L., Van~Laethem, J.-L., Maurel, J., Richardson, G., et~al. (2007).
\newblock Open-label phase iii trial of panitumumab plus best supportive care
  compared with best supportive care alone in patients with
  chemotherapy-refractory metastatic colorectal cancer.
\newblock {\em Journal of clinical oncology}, 25(13):1658--1664.

\bibitem[Wang and Ramdas, 2022]{wang2022false}
Wang, R. and Ramdas, A. (2022).
\newblock False discovery rate control with e-values.
\newblock {\em Journal of the Royal Statistical Society: Series B (Statistical
  Methodology)}, 84(3):822--852.

\bibitem[Xia et~al., 2020]{xia2020gap}
Xia, Y., Cai, T.~T., and Sun, W. (2020).
\newblock Gap: A general framework for information pooling in two-sample sparse
  inference.
\newblock {\em Journal of the American Statistical Association}.

\bibitem[Zhang and Chen, 2022]{zhang2022covariate}
Zhang, X. and Chen, J. (2022).
\newblock Covariate adaptive false discovery rate control with applications to
  omics-wide multiple testing.
\newblock {\em Journal of the American Statistical Association},
  117(537):411--427.

\bibitem[Zhang et~al., 2026]{zhang2026improve}
Zhang, X., Wang, L., Li, C., Lin, C., and Zhao, H. (2026).
\newblock Improve power of knockoffs with annotation information of covariates.
\newblock {\em arXiv preprint arXiv:2601.02583}.

\bibitem[Zhao and Sun, 2025]{zhao2025false}
Zhao, Z. and Sun, W. (2025).
\newblock False discovery rate control for structured multiple testing:
  Asymmetric rules and conformal q-values.
\newblock {\em Journal of the American Statistical Association},
  120(550):805--817.

\end{thebibliography}

\end{document}